\documentclass[sigconf]{acmart}

\usepackage{booktabs, graphicx, makecell, float}
\usepackage{multirow}
\usepackage{colortbl}
\usepackage{pifont}
\usepackage{subcaption}
\usepackage{stfloats}
\usepackage{soul}
\usepackage{algorithm}
\usepackage{algpseudocode}\usepackage{enumitem}
\usepackage{enumitem} 
\setlist[itemize]{leftmargin=1.8em, labelsep=0.4em}

\definecolor{withem}{rgb}{0.0, 0.44, 0.69}
\definecolor{withoutem}{rgb}{0.83, 0.36, 0.0}
\AtBeginDocument{%
  }

\setcopyright{acmlicensed}
\copyrightyear{2027}
\acmYear{2027}
\acmDOI{XXXXXXX.XXXXXXX}

\setcopyright{acmlicensed}
\makeatletter\@printpermissionfalse\makeatother
\renewcommand\footnotetextcopyrightpermission[1]{}
\copyrightyear{2027}
\acmYear{2027}
\acmDOI{XXXXXXX.XXXXXXX}
\acmISBN{978-1-4503-XXXX-X/2027/06}

\usepackage{pgfplots}
\pgfplotsset{compat=1.18}
\usepgfplotslibrary{groupplots}
\begin{document}

\title{Weight-Generative Distillation for Efficient Semantic Filtering}

\author{Zijie Zhao}
\orcid{0009-0002-2376-6300}
\affiliation{%
  \institution{University of Pennsylvania}
  \city{Philadelphia}
  \state{PA}
  \country{USA}
}
\email{bytez@seas.upenn.edu}

\author{Ryan Marcus}
\orcid{0000-0002-1279-1124}
\affiliation{%
  \institution{University of Pennsylvania}
  \city{Philadelphia}
  \state{PA}
  \country{USA}
}
\email{rcmarcus@seas.upenn.edu}

\renewcommand{\shortauthors}{Zhao and Marcus}

\begin{abstract}
Next-generation DBMSes must have the ability to process natural language semantic predicates.
However, existing techniques that either evaluate an LLM on each tuple or distill a proxy model from a subset of labeled data must still pay for expensive LLM inference. We propose \emph{Weight-Generative Distillation} (WGD): We train a single hypernetwork that maps natural language predicates \textit{directly} to lightweight classifiers.
At query time, a single forward pass of the hypernetwork generates a low-cost classifier that scans the entire collection and outputs the predictions, without requiring labeled examples or parameter updates. We evaluate WGD on 80 predicates across four corpora with an average of 11,772 documents each. WGD achieves classification accuracy comparable to that of the Transformer-based cross-encoder (87.13\% vs. 87.93\%) while delivering \textbf{orders of magnitude higher throughput}. Specifically, WGD scans 117.84M document tokens/s on an NVIDIA RTX A6000 and 28.90M on an AMD Ryzen 7 9700X, corresponding to \textbf{5,716\(\times\)} and \textbf{51,384\(\times\)} the throughput of the cross-encoder, respectively.
\end{abstract}

\keywords{Semantic filter, Natural language processing, Database}
\maketitle
\begin{figure*}[b!]
\centering
\includegraphics[width=\textwidth]{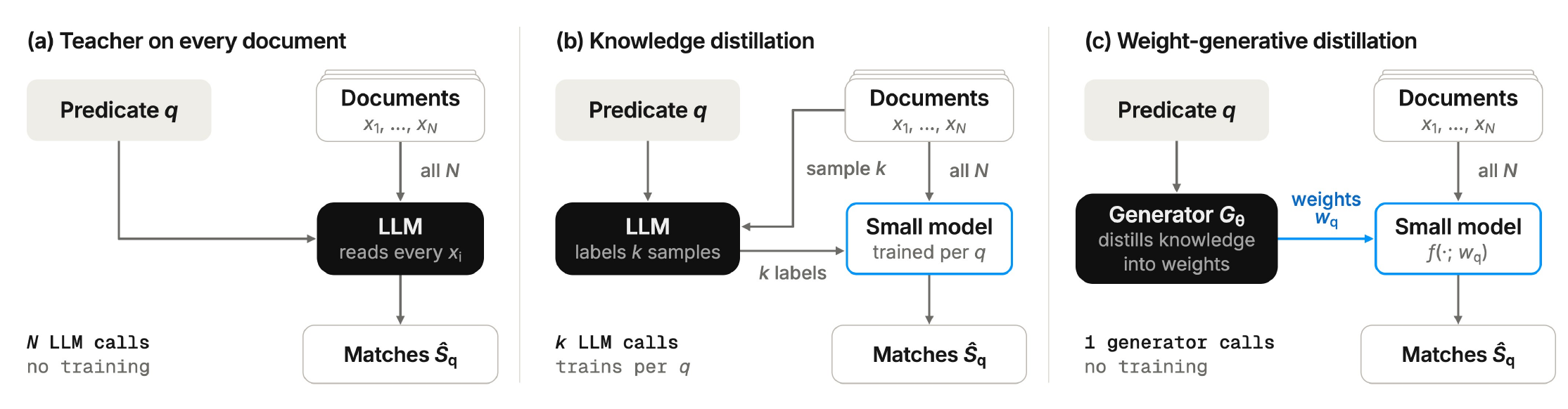}
\caption{Three ways to apply a semantic filter with predicate $q$ to $N$ documents. (a) The teacher LLM reads every document. (b) The teacher labels $k$ sampled documents and trains a small model for each predicate. (c) Weight-generative distillation maps $q$ directly to the weights of a small model, with one generator call per predicate.}
\Description{Three side-by-side workflows: a teacher reads every document; a teacher labels samples to train a small model; and a generator produces a small model directly from the predicate to filter all documents.}
\label{fig:wgd-introduction}
\end{figure*}
\section{Introduction}
Large language models are increasingly used to process unstructured data. For example, a medical researcher might use one to find proteins that can cross the blood--brain barrier in a large collection of medical papers~\cite{jones_self_2026}, while a company's data analyst might use one to find all complaints about a product's quality~\cite{russo_carnot_2026}. Such tasks are collectively referred to as \emph{semantic filtering}~\cite{patel_semantic_2025,palim,shankar_docetl_2025, sembench, jo_thalamusdb_2024, zimmerer_semceb_2026}.

\begin{table}[t]
\centering
\caption{Comparison of semantic filtering approaches processing one predicate, averaged over four datasets. F1 scores are computed against the labels of the reference model (Qwen3.8).}
\label{tab:approach-comparison}
\vspace{-5pt}
\begin{tabular}{lcc}
\hline
Method & Time & F1 Score \\
\hline
LLM (Qwen3.8 Flash) & 5536s & 100\% (Assumed) \\
Small LLM (Gemma 4 E4B) &91.84s & 69.98\% \\
ScaleLLM~\cite{alaparthi_scalellm_2025, chung_100x_2026} (k=1000,  Qwen) & 547.64s & 47.34\% \\
ScaleLLM (k=1000, Small LLM) & 9.33 s & 42.16\% \\
\rowcolor[rgb]{0.90,0.93,0.96} WGD (k = 0)& \textbf{50 ms} & 62.60\% \\
Majority Class& -- & 7.11\% \\
\hline
\end{tabular}
\vspace{-12pt}
\end{table}
Existing approaches to semantic filtering typically follow one of two paths. As shown in Figure~\ref{fig:wgd-introduction}(a), one approach~\cite{palim, shankar_docetl_2025, patel_semantic_2025} invokes a large language model (LLM) once for each of the $N$ documents to evaluate a predicate $q$. High-quality LLMs may take several seconds to respond, while cheaper LLMs may still take milliseconds per document~\cite{sembench}. They still struggle to achieve latency suitable for interactive use. A more efficient approach, as shown in Figure~\ref{fig:wgd-introduction}(b), samples a subset of documents, labels them with the LLM, and then trains a proxy model on these labels to filter the collection~\cite{chung_100x_2026, alaparthi_scalellm_2025,  kim_fast_2026}. Although this approach reduces the number of LLM calls, proxy models typically perform poorly and require a large number of examples for training. 

We propose \emph{Weight-Generative Distillation} (WGD), which trains a neural network to construct a classifier from the predicate text alone.
In Figure~\ref{fig:wgd-introduction}(c), a single call to a hypernetwork~\cite{ha_hypernetworks_2017} produces $w_q = G_\theta(q)$, the parameters of the new classifier.
The generated classifier then scans all $N$ documents. Even on a desktop CPU, this approach completes the task quickly enough to support interactive use.

A major challenge in designing WGD is selecting an architecture for the small model, which must be computationally efficient and still able to represent the semantics of a document. We combine a static embedding model~\cite{wada_static_2025} with a dilated convolutional neural network (CNN)~\cite{lecun_gradient-based_1998, yu_multi-scale_2016, kim_convolutional_2014} as the proxy model architecture for WGD. We adopt static embeddings because they retain rich semantic information at minimal computational cost. Although these embeddings are inherently context-independent, aggregating a token's embedding with those of its neighboring tokens can approximate contextual meaning. We therefore employ a CNN to efficiently capture local contextual information. Compared with simple averaging~\cite{wada_static_2025}, learnable convolutional filters provide a more flexible mechanism for modeling local semantic interactions. CNNs also share parameters across positions and parallelize well on both CPUs and GPUs, which keeps the latency of a full scan low (Section~\ref{sec:scan-throughput}).

The second challenge is how to effectively train the weight generator. The most relevant existing training data come from natural language inference (NLI)~\cite{bowman_large_2015}, but such data typically associate a single hypothesis with a single premise and do not enable our generator to learn effective classification boundaries. 

We therefore build training data from existing text classification datasets and with the help of LLMs.
For existing text classification datasets, we reformulate class labels as natural language predicates and use the corresponding annotations to sample positive and negative documents.
However, predefined class labels capture only a limited subset of the semantic distinctions that users may express in their queries. To cover more predicates, we use LLMs to discover fine-grained semantic distinctions among documents sharing the same topic and formulate these distinctions as natural language predicates.
The full pipeline yields over 1.1 million training groups, each consisting of a predicate and a collection of documents.
We then use a pretrained decision model, d1-2B~\cite{agarwal_lfm3_2026}, to assign a probability to each document--predicate pair, providing soft supervision that is used to train the weight generator through knowledge distillation~\cite{hinton_distilling_2015}.

By combining these sources, the training set covers both established class labels and finer distinctions that may not appear as dataset labels.

In summary, this paper makes three main contributions:
\begin{enumerate}
\item We bring text-conditioned weight generation to semantic filtering.
Weight-Generative Distillation (WGD) trains a hypernetwork to map a natural
language predicate to all convolutional and readout weights of a lightweight classifier, supervised only
by a teacher's predictions on documents. A new predicate needs
one generator call and no labels, teacher calls, or training.

\item We design the generated classifier as a convolutional network over
distilled static word embeddings. Unlike prior query- or task-conditioned generators for text, which emit a
scoring head over precomputed document vectors or adapters for a Transformer,
WGD generates the feature extractor itself, so a scan needs neither a
Transformer nor precomputed document vectors. 

\item We develop a scalable training data construction pipeline that combines
existing text classification datasets with LLM-based discovery of
fine-grained semantic predicates, yielding over 1.1 million training groups
for distillation.
\end{enumerate}

\section{Problem Definition}
\label{sec:problem-definition}

\paragraph{Semantic filtering.}
Given a collection of documents $D=(x_1,\ldots,x_N)$ and a natural language predicate $q$, a semantic filter returns every row that satisfies $q$.
For example, a user may want all papers that propose a new indexing method to improve query performance.
Let $y_i(q)\in\{0,1\}$ denote the reference decision for row $i$.
The target result is $S_q=\{i\mid y_i(q)=1\}$.

\paragraph{Zero-shot execution.}
We generate classifier weights $w_q$ once from the predicate text and reuse them to compute a logit $s_i(q)$ for each document independently and in parallel.
\[
w_q=G_\theta(q), \qquad s_i(q)=f_\phi(x_i;w_q).
\]
We learn $\theta$ and $\phi$ offline from a pretrained decision model. 
These parameters remain fixed across queries.
At query time, the zero-shot filter returns $\widehat S_q=\{i\mid s_i(q)>0\}$ without labeled examples for $q$ or parameter updates.
In a separate setting that allows acquiring a few labeled examples, we use $k$ labeled documents to calibrate the scores for $q$ and evaluate on the remaining documents.

\paragraph{Quality and cost.}
Our goal is to reduce filtering time while preserving agreement with the reference decisions.
We compute accuracy for each predicate and report the unweighted mean.
On a document collection, let $\bar c_{\mathrm{r}}$ be the mean time per document when we use the reference model.
Let $\bar c_{\mathrm{scan}}$ be the corresponding time for the generated classifier.
Weight generation and other preparation work incur a one-time cost $C_{\mathrm{setup}}(q)$ per predicate.
Generating a classifier reduces total execution time when
\[
\bar c_{\mathrm{scan}}+\frac{C_{\mathrm{setup}}(q)}{N}<\bar c_{\mathrm{r}}.
\]
As $N$ grows, the one-time setup cost is amortized over more documents, so the average total time per document approaches $\bar c_{\mathrm{scan}}$.

\section{Weight-Generative Distillation}
\label{sec:weight-generative-distillation}

\begin{figure}[b]
\centering
\includegraphics[width=.82\linewidth]{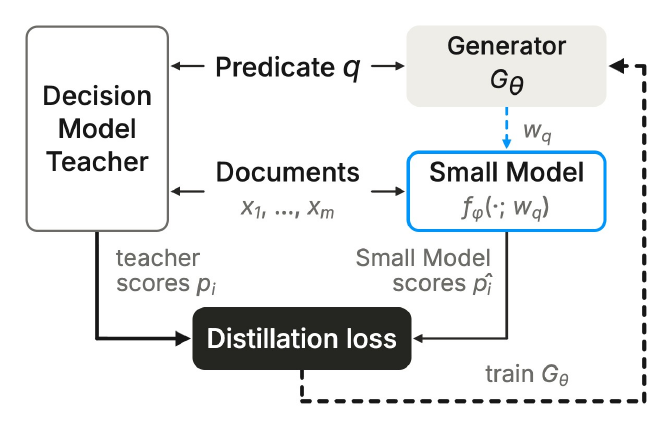}
\caption{Weight-generative distillation. The decision-model teacher scores predicate--document pairs. The generator maps the predicate to weights for a small model, whose scores are compared with the teacher scores to train the generator.}
\Description{The predicate and documents feed a cross-encoder teacher. The predicate also feeds a weight generator, which supplies weights to a small model that scores the documents. A distillation loss compares teacher and small-model scores and trains the generator.}
\label{fig:wgd-distillation}
\end{figure}

We train $G_\theta$ to map predicate text to classifier weights.
For each predicate, we generate one classifier and compare its predictions across a group of documents with those of a teacher decision model.
The resulting errors provide the training signal for $G_\theta$.
Figure~\ref{fig:wgd-distillation} illustrates this process.

\subsection{Target Network}
\label{sec:target-network}

\begin{figure}[t]
\centering
\includegraphics[width=.72\linewidth]{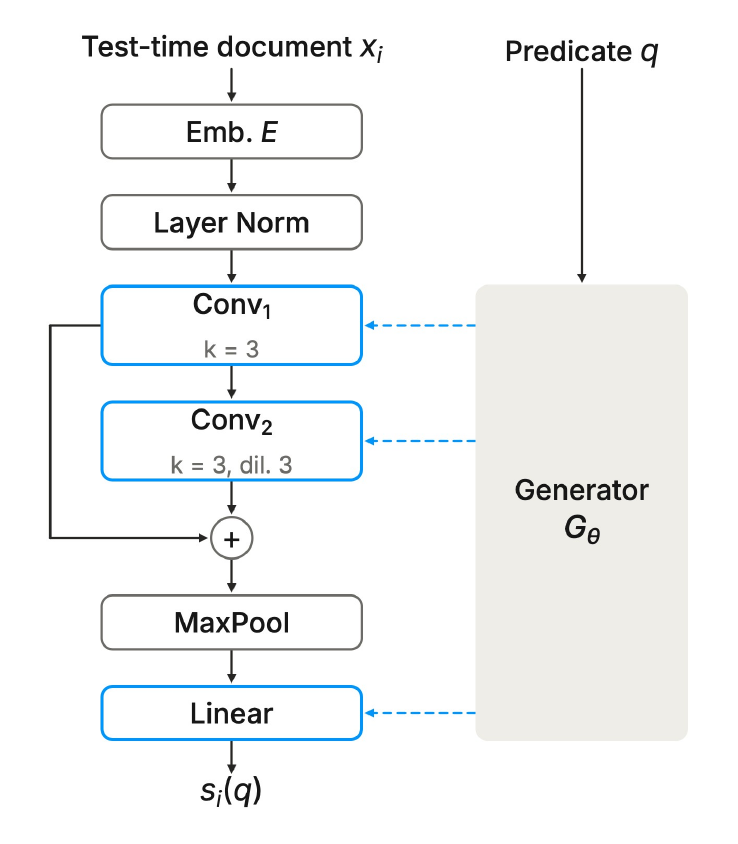}
\caption{Target network architecture. The generator $G_\theta$ maps predicate $q$ to the weights of the convolutional and linear layers; the resulting CNN scores each test-time document $x_i$.}
\Description{A test-time document passes through embeddings, layer normalization, two convolutional layers with a residual connection, max pooling, and a linear readout. A generator takes the predicate and supplies weights to the convolutional and linear layers.}
\label{fig:target-network}
\end{figure}

Figure~\ref{fig:target-network} illustrates the architecture.
Our target network $f_\phi(\cdot;w_q)$ is a two-layer convolutional neural network (CNN) that takes a sequence of 256-dimensional static word embeddings as input. We choose this architecture for its high runtime efficiency and because its weight-sharing mechanism simplifies weight generation.
For each predicate $q$, $G_\theta$ generates all parameters of the two convolutions and the final affine readout.
The predicate thus determines both which phrases the filters detect and how much each detection contributes to the document score. We apply layer normalization to each word vector before the first convolution.
Each convolution uses 128 filters of width three and is followed by a GELU activation.
The first layer combines adjacent word vectors.
The second layer uses a dilation of three to fuse information from the first layer, giving each output a receptive field of nine tokens.
We add the two layers' outputs at each position and apply max pooling over all valid positions in each channel~\cite{kim_convolutional_2014}.
The final affine readout maps the resulting 128-dimensional vector to the output logit $s_i(q)$.

Unlike a Transformer, the CNN has a fixed receptive field of nine tokens and cannot contextualize a word using the entire document. This makes high-quality input embeddings important.
We initialize the embedding table $E$ with the state-of-the-art static word embeddings of Wada et al.~\cite{wada_static_2025}.
These embeddings are distilled from a Transformer: its contextual representations of each word are averaged across many sentences, and the resulting vectors are refined to preserve sentence similarities.
Each occurrence of a word $v$ receives the same vector $E[v]$, which retains semantic information learned from its varied contexts.

\subsection{Weight Generator}
\label{sec:weight-generator}

\begin{figure}[t]
\centering
\includegraphics[width=.85\linewidth]{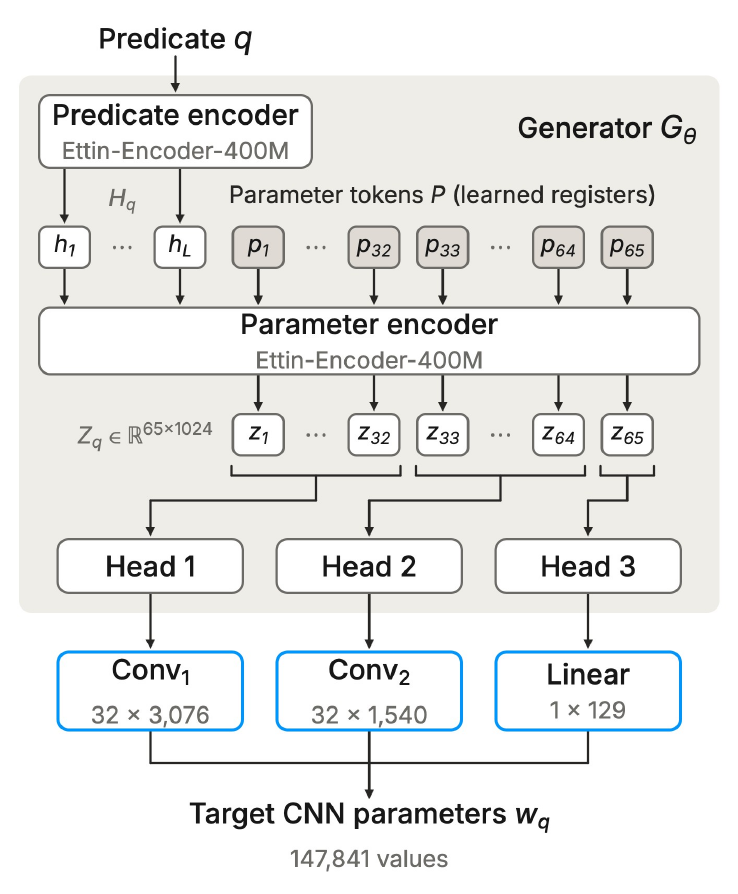}
\caption{Weight generator. The predicate representations and 65 learned parameter tokens are processed by the parameter encoder. The output states are grouped and projected to the parameters of the two convolutional layers and the readout.}
\Description{A predicate encoder produces representations that are concatenated with 65 learned parameter tokens and passed to a parameter encoder. Three groups of output states feed projection heads for the two convolutional layers and the readout of the target CNN.}
\label{fig:weight-generator}
\end{figure}

The weight generator $G_\theta$ is a hypernetwork~\cite{ha_hypernetworks_2017}
that maps a natural language predicate $q$ to the parameters $w_q$
of the target CNN.
It consists of two Transformer encoders and three projection heads.
The first encoder produces contextual representations of the predicate,
and the second converts these representations into a fixed number of
hidden states from which we generate the CNN parameters.
Figure~\ref{fig:weight-generator} illustrates the architecture.


We initialize the predicate encoder with a pretrained
Ettin-Encoder-400M~\cite{weller_seq_2026}
and fine-tune it during distillation.
Given a predicate $q$ of length $L$, the encoder produces a sequence
of contextualized token representations
$H_q \in \mathbb{R}^{L \times 1024}$.
We retain all token representations so that the generator can attend
to different parts of the predicate when producing different
classifier parameters.
The number of CNN parameters is fixed, whereas the length of the
predicate varies.
To map predicates of different lengths to a fixed number of outputs, similar to previous work~\cite{zhmoginov_hypertransformer_2022}, 
we introduce 65 learned \emph{parameter tokens}
$P \in \mathbb{R}^{65 \times 1024}$.
We append these tokens to $H_q$ and feed the combined sequence
into a second Transformer encoder, which we refer to as the
\emph{parameter encoder}.
Both encoders have 28 layers, 16 attention heads per layer, and
a hidden dimension of 1,024.
They have separate parameters, and we initialize the parameter
encoder randomly.  Through bidirectional self-attention, the parameter tokens
incorporate information from the predicate and from one another.
We retain the output states corresponding to the parameter tokens,
\[
Z_q =
\operatorname{Encoder}_{\mathrm{param}}
\left([H_q;P]\right)_{L+1:L+65},
\]
where $[H_q;P]$ denotes concatenation along the sequence dimension.
Although the input parameter tokens are shared across predicates,
their output states $Z_q \in \mathbb{R}^{65 \times 1024}$
depend on $q$.

\paragraph{Generating CNN parameters.}
We use three separate projection heads to generate the parameters
of the two convolutional layers and the affine readout.
Each head applies layer normalization, a linear projection from
1,024 to 512 dimensions, a GELU activation, dropout with probability
0.1 during training, and a linear projection.

We assign the first 32 states of $Z_q$ to the first convolution
and the next 32 states to the second convolution.
Each state generates four convolutional filters and their biases,
giving 128 filters per layer.
For a convolution with $d$ input channels and kernel width three,
each filter requires $3d$ weights and one bias. We reshape these outputs into the convolutional weight tensors
and their corresponding bias vectors. The third projection head maps the remaining parameter token
to 128 readout weights and one bias.
Together, the three heads generate all 147,841 predicate-specific
parameters of the target CNN in a single forward pass.
The resulting weights $w_q$ are reused across the entire collection,
so neither Transformer encoder needs to run during the document scan.

\subsection{Training Data Construction}
\label{sec:training-data}

Each training batch has the form
\[
\mathcal{B}_q = \bigl(q, (x_i,p_i)_{i=1}^{m}\bigr),
\]
where $p_i$ is the probability assigned by the decision-model teacher to a positive answer for predicate $q$ on document $x_i$.
We construct predicates in two ways.

\paragraph{Transferring labeled classification tasks.}
We express each selected class label as a statement about a single document.
For example, the OpenAlex~\cite{priem_openalex_2022} topic \emph{Machine Learning in Healthcare} yields the predicate ``This paper is about applying machine learning in healthcare.''
For movie reviews, the label \emph{positive} becomes ``This movie review expresses positive sentiment.'' 

To provide a stable direction for training and avoid batches containing only positive or only negative examples, we balance each batch using the source annotations, with 12 positive and 20 negative examples. We mix random negatives with harder cases, such as papers in related categories or reviews with similar wording but opposite sentiment.
We also use a natural language inference (NLI) dataset, where each example typically pairs a premise with a hypothesis. For each hypothesis, we ask a large language model to generate premises that support, contradict, or are unrelated to it. 

\paragraph{Discovering predicates in unlabeled corpora.}
Papers on machine learning in healthcare share a topic label even when they evaluate their models in different ways.
To discover such distinctions \emph{within} a topic, we sample papers from every OpenAlex topic across different scientific domains and then mine predicates from them.

We start by identifying dimensions. A \emph{dimension} is a question whose answer varies among papers on the same topic.
In each round, we give Gemma 4 31B~\cite{team_gemma_2026} excerpts from 64 papers and the dimensions discovered so far.
Gemma proposes new dimensions and identifies answers to both new and existing questions, listing the papers that support each answer.
We stop after two consecutive rounds without a new dimension or after 25 rounds.
Gemma then merges overlapping dimensions, groups related answers into categories, and writes one affirmative predicate per category.

For example, Gemma distinguished retrospective, prospective, and mixed \emph{evaluation settings} in the healthcare topic.
The prospective category yielded ``This text employs a prospective evaluation setting to test the model on new data.''

We then use d1-2B~\cite{agarwal_lfm3_2026} to score each predicate against all documents in its topic.
For sampling, we count $p_i>0.5$ as positive, giving 72 positives for the prospective evaluation predicate.
We further remove predicates whose binary decisions have an absolute Pearson correlation of at least $0.7$ with those of an earlier retained predicate in the same topic. Each retained predicate yields one to three groups of 32 papers from its topic.
We sample 7 to 12 positives, select up to 12 negatives among their nearest neighbors by cosine similarity of mean word embeddings, and fill each group with random negatives.

\subsection{Distillation Objective and Training}
\label{sec:distillation-training}

For each training batch $\mathcal{B}_q$, we generate one set of weights $w_q=G_\theta(q)$ from the predicate alone and use it to score every document in the group.
Let $j$ index the $n$ document--predicate pairs in a minibatch.
For each pair, the student predicts $\hat{p}_j=\sigma(s_j(q_j))$, where $\sigma$ is the sigmoid function.
Using the stored teacher probabilities $p_j$ as soft targets, we minimize the binary cross-entropy
\[
\mathcal{L}=-\frac{1}{n}\sum_{j=1}^{n}\bigl[p_j\log\hat{p}_j+(1-p_j)\log(1-\hat{p}_j)\bigr].
\]
We weight pairs equally, so each group's weight in the loss is proportional to its size. The gradient with respect to each logit is $(\hat{p}_j-p_j)/n$.
Because all documents in a group share $w_q$, their gradients with respect to these weights add up.
We backpropagate the sum through $G_\theta$.
The teacher thus supervises the mapping from predicate text to CNN weights through its predictions on documents, without supplying any target weights.

We jointly optimize the generator parameters $\theta$ and the shared parameters $\phi$ with AdamW~\cite{loshchilov_decoupled_2019}.
We shuffle the groups at the start of each epoch and train for seven epochs (40,726 updates) with up to 192 groups per minibatch.
Peak learning rates are $3\times10^{-5}$ for the predicate encoder, $2\times10^{-4}$ for the word embeddings, and $10^{-4}$ for all other trainable parameters.
We increase the rates linearly for 500 updates, hold them constant, and decay them linearly over the final $20\%$ of training.

\section{Experiments}
\label{sec:experiments}

We evaluate how well Weight-Generative Distillation (WGD) filters documents from the predicate alone, how much it benefits from labeled examples, and how quickly it scans a collection.

\subsection{Experimental Setup}
\label{sec:experimental-setup}

\paragraph{Corpora and predicates.}
We evaluate 20 predicates on each of four corpora: PubMed abstracts~\cite{national_library_of_medicine_pubmed_nodate}, GovReport summaries~\cite{huang_efficient_2021}, BigPatent abstracts~\cite{sharma_bigpatent_2019}, and the titles and abstracts of database papers (DBPaper). Following the protocol of Kim et al.~\cite{kim_fast_2026}, we generated the predicates for each corpus and checked each one by hand for domain fit and meaning; none was discarded. Table~\ref{tab:corpora} summarizes the resulting 941,780 document--predicate pairs. 

\begin{table}[t]
  \centering
  \small
  \setlength{\tabcolsep}{4pt}
  \caption{Evaluation corpora. The positive rate is the mean fraction of documents satisfying a predicate according to the reference model. Tokens are counted with the WGD tokenizer.}
  \label{tab:corpora}
  \begin{tabular}{lrrrr}
    \toprule
    Corpus & Documents & Predicates & Tokens (mean) & Positive (\%) \\
    \midrule
    PubMed      & 10,000 & 20 & 154.5 & 41.15 \\
    GovReport   & 10,000 & 20 & 498.4 & 10.57 \\
    BigPatent   & 10,000 & 20 & 101.5 & 15.52 \\
    DBPaper     & 17,089 & 20 & 181.9 & 11.93 \\
    \midrule
    All corpora & 47,089 & 80 & 226.2 & 19.79 \\
    \bottomrule
  \end{tabular}
\end{table}

\paragraph{Reference labels.}
The binary decisions output by Qwen3.8-Flash-Next~\cite{nvidia_nvidiaqwen38-flash-next-nvfp4_2026} serve as reference labels, so every metric measures agreement with that model. We note that the reference is neither the distillation teacher nor one of the evaluated models. A filter that rejects every document already agrees with it on 80.21\% of pairs, and on 89.43\% for GovReport. We therefore read accuracy against this floor and rely on positive-class F1 and on ranking metrics to compare methods.

\paragraph{Methods.}
We compare WGD with five families of alternatives covering seven baselines:

\begin{itemize}
  \item \textbf{Cross-encoders.} A ModernBERT-style encoder-only Transformer model that reads the document and predicate jointly. We evaluate a pretrained 1B Ettin-encoder~\cite{weller_seq_2026} model, which receives the same predicate phrasing as WGD. It represents the typical performance of a cross-encoder.
  
  \item \textbf{Decision models.} LiquidAI's d1-2B~\cite{agarwal_lfm3_2026} is the model whose Yes probabilities supervise WGD (Section~\ref{sec:training-data}), so its results show how much of the teacher the student retains. For d1-2B we ask ``Is it true that this text [predicate]?'' alongside the document. 
  
  \item \textbf{Per-predicate training.} Following the mainstream industrial approach~\cite{chung_100x_2026, alaparthi_scalellm_2025}, we fit a logistic regression (LR) classifier per predicate on cached document vectors, representing the approach of Figure~\ref{fig:wgd-introduction}(b). SWE-LR uses the normalized mean of the 256-dimensional static word embeddings~\cite{wada_static_2025}. Qwen-LR uses 4,096-dimensional Qwen3-Embedding-8B vectors~\cite{zhang_qwen3_2025} and tests whether a much larger document encoder can substitute for predicate-specific filters. When all sampled labels agree, LR predicts that class for every document.
  \item \textbf{Embedding distance.} A zero-shot baseline tests whether embeddings alone can decide a predicate. With the Qwen3-Embedding-8B encoder we embed ``It is true that this text \{predicate\}.'' and ``It is not true that this text \{predicate\}.'' and predict a match when the affirmative statement has the smaller cosine distance to the document (ties are negative). 
  \item \textbf{Hypencoder~\cite{killingback_hypencoder_2025}.} To test whether the generator needs to produce
a feature extractor, we train it to produce only a classifier head over a
fixed document vector, as Hypencoder does for retrieval. We generate only a classifier that operates on mean-pooled static word embeddings.
\emph{Head-Linear} generates a linear classifier and
\emph{Head-MLP} generates a two-layer MLP of width 256. We use the same generator architecture as WGD.
\end{itemize}

\paragraph{Label budgets.}
For each predicate we draw five random permutations of the documents and share them across methods. We reveal the first $k$ labels of each permutation, for $k \in \{0, 1, 10, 100, 200, \allowbreak 500, 1000\}$, and evaluate on the remaining documents. At $k = 0$, WGD predicts a match when its logit is positive, Ettin-encoder-1b when the entailment probability exceeds 0.5, and d1-2B when the Yes probability exceeds 0.5 (ties are negative). For $k > 0$ the neural models stay frozen and we fit an affine calibration $a \cdot s + b$ for each model and predicate, where $s$ is the logit of a positive decision. For d1-2B, $s$ is the logit of the Yes probability, and all budgets reuse the same model outputs. We minimize the summed binary cross-entropy subject to $a > 0$, with penalty $2(a - 1)^2 + b^2/2$, and predict a match when $a \cdot s + b > 0$. Calibration can therefore move a model's threshold but cannot reorder its documents. 

\paragraph{Metrics.}
We compute accuracy, precision, recall, and positive-class F1 for each predicate and draw, average over draws, and give all predicates equal weight. An empty result has zero precision. To separate ranking quality from threshold placement, we also report the AUROC and average precision (AP) of each model's uncalibrated scores, and the accuracy and F1 at the best single threshold per predicate. The best threshold is chosen with the evaluation labels, so it is an empirical upper bound on what a threshold can achieve. We estimate pointwise 95\% confidence intervals from 10,000 paired bootstrap samples of predicates, resampling within each corpus after averaging the five draws. Intervals for differences between methods use the same resamples.

\subsection{Zero-Shot Semantic Filtering}
\label{sec:zero-shot-filtering}

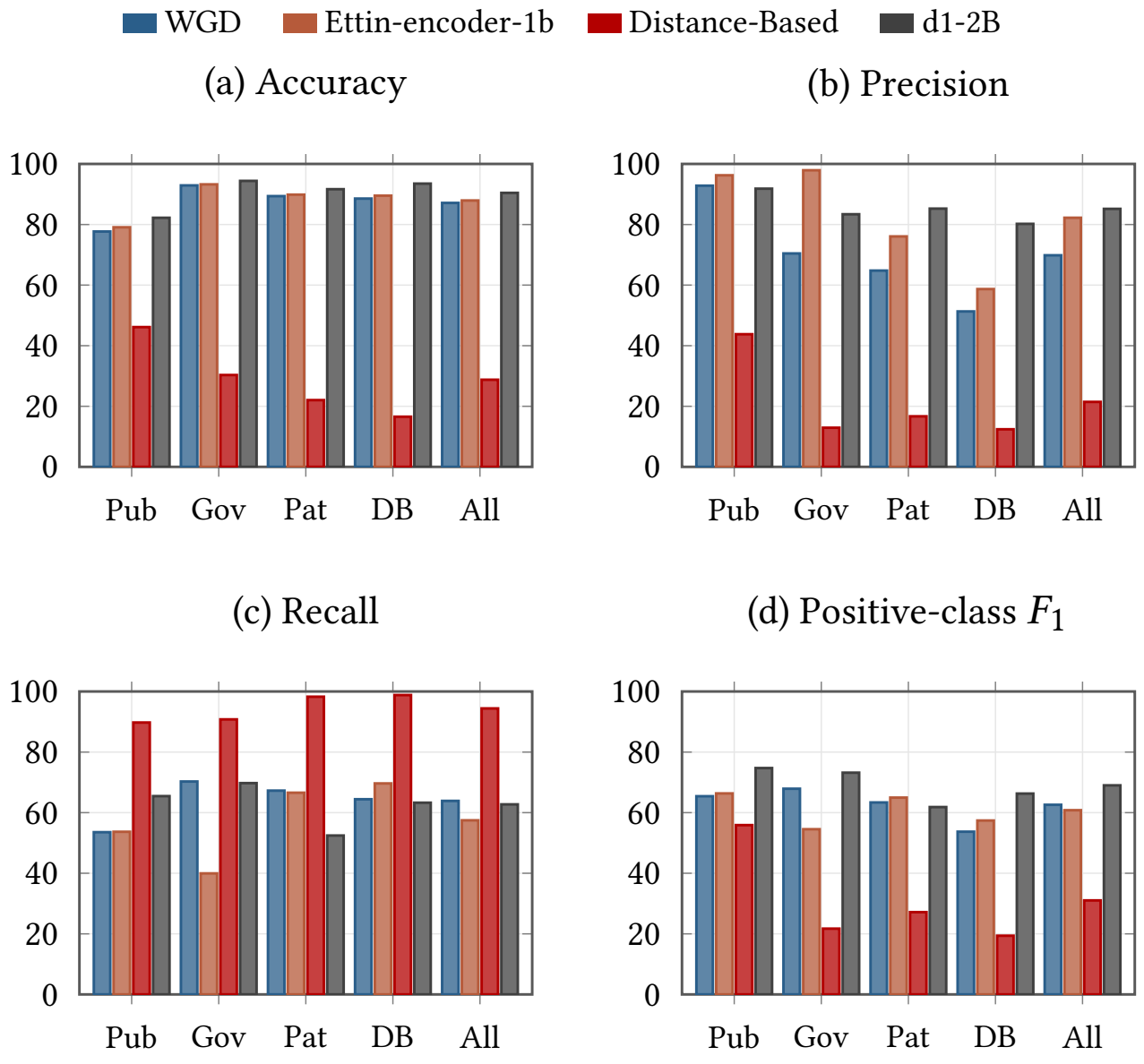
\begin{figure}[!htbp]
\centering
\definecolor{wgdblue}{HTML}{2A5E8A}
\definecolor{modernrust}{HTML}{B65A3A}
{\footnotesize \textcolor{wgdblue}{\rule{7pt}{4pt}} WGD \quad \textcolor{modernrust}{\rule{7pt}{4pt}} Ettin-encoder-1b\quad  \textcolor{red!70!black}{\rule{7pt}{4pt}} Distance-Based \quad \textcolor{darkgray}{\rule{7pt}{4pt}} d1-2B}
\par\smallskip
\resizebox{\columnwidth}{!}{%
\begin{tikzpicture}
\begin{groupplot}[
group style={group size=2 by 2, horizontal sep=0.8cm, vertical sep=1.2cm},
width=4cm, height=3.2cm, ybar=0.5pt, /pgf/bar width=2.5pt,
ymin=0, ymax=100, ytick={0,20,40,60,80,100},
xtick={1,2,3,4,5}, xticklabels={Pub,Gov,Pat,DB,All},
tick label style={font=\tiny}, title style={font=\scriptsize},
grid=major, grid style={gray!20, line width=0.2pt},
axis line style={black!65, thin}, major tick length=1.5pt,
enlarge x limits={abs=0.6}]
\nextgroupplot[title={(a) Accuracy}]
\addplot[draw=wgdblue, fill=wgdblue!75] coordinates {(1,77.69) (2,92.91) (3,89.37) (4,88.56) (5,87.13)};
\addplot[draw=modernrust, fill=modernrust!75] coordinates {(1,79.09) (2,93.25) (3,89.86) (4,89.52) (5,87.93)};
\addplot[draw=red!70!black, fill=red!70!black!75] coordinates {(1,46.1365) (2,30.3180) (3,22.0360) (4,16.5533) (5,28.7610)};
\addplot[draw=darkgray, fill=darkgray!75] coordinates {(1,82.220000000) (2,94.400000000) (3,91.656500000) (4,93.501960325) (5,90.444615081)};
\nextgroupplot[title={(b) Precision}]
\addplot[draw=wgdblue, fill=wgdblue!75] coordinates {(1,92.82) (2,70.45) (3,64.79) (4,51.31) (5,69.84)};
\addplot[draw=modernrust, fill=modernrust!75] coordinates {(1,96.25) (2,97.91) (3,76.07) (4,58.69) (5,82.23)};
\addplot[draw=red!70!black, fill=red!70!black!75] coordinates {(1,43.7815) (2,12.9228) (3,16.6826) (4,12.4043) (5,21.4478)};
\addplot[draw=darkgray, fill=darkgray!75] coordinates {(1,91.832565526) (2,83.386426825) (3,85.247185835) (4,80.216055350) (5,85.170558384)};
\nextgroupplot[title={(c) Recall}]
\addplot[draw=wgdblue, fill=wgdblue!75] coordinates {(1,53.55) (2,70.28) (3,67.27) (4,64.43) (5,63.88)};
\addplot[draw=modernrust, fill=modernrust!75] coordinates {(1,53.69) (2,39.95) (3,66.58) (4,69.65) (5,57.47)};
\addplot[draw=red!70!black, fill=red!70!black!75] coordinates {(1,89.7515) (2,90.7903) (3,98.2691) (4,98.8201) (5,94.4078)};
\addplot[draw=darkgray, fill=darkgray!75] coordinates {(1,65.456033657) (2,69.753046563) (3,52.450164766) (4,63.285427214) (5,62.736168050)};
\nextgroupplot[title={(d) Positive-class $F_1$}]
\addplot[draw=wgdblue, fill=wgdblue!75] coordinates {(1,65.42) (2,67.90) (3,63.37) (4,53.72) (5,62.60)};
\addplot[draw=modernrust, fill=modernrust!75] coordinates {(1,66.35) (2,54.53) (3,64.97) (4,57.40) (5,60.81)};
\addplot[draw=red!70!black, fill=red!70!black!75] coordinates {(1,55.8847) (2,21.7130) (3,27.1630) (4,19.3764) (5,31.0342)};
\addplot[draw=darkgray, fill=darkgray!75] coordinates {(1,74.722528433) (2,73.195760243) (3,61.846504087) (4,66.295774678) (5,69.015141860)};
\end{groupplot}
\end{tikzpicture}%
}
\caption{Zero-shot filtering (\%). Each corpus contributes 20 predicates. Pub, Gov, Pat, and DB denote PubMed, GovReport, BigPatent, and DBPaper; All averages over all 80 predicates. Distance-Based denotes the distance-based zero-shot baseline.}
\Description{Four grouped bar charts compare accuracy, precision, recall, and positive-class F1 for WGD, Ettin-encoder-1b, d1-2B, and the distance-based zero-shot baseline across four corpora and their equal-predicate average. The distance baseline has lower accuracy, precision, and F1 but higher recall.}
\label{fig:zero-shot}
\end{figure}

{\sloppy With no labeled examples, WGD is comparable to a 1.0B-parameter cross-encoder in accuracy and F1 (Figure~\ref{fig:zero-shot}). WGD reaches 87.13\% accuracy and 62.60\% F1; Ettin-encoder-1b reaches 87.93\% and 60.81\%. Neither difference is distinguishable from zero ($-0.80$ points, 95\% CI $[-1.94, 0.28]$, and $+1.79$ $[-1.43, 4.87]$). The teacher d1-2B leads WGD by 3.31 accuracy points $[2.38,\allowbreak 4.32]$ and 6.41 F1 points $[3.97, 8.80]$. Accuracy compresses these differences because of the all-negative floor. On GovReport the three models lie within 1.5 points of each other (92.91\% to 94.40\%) and within 5 points of the floor, while their recall ranges from 39.95\% to 70.28\%. We therefore separate two questions: where each model places its threshold, and how well it ranks documents (Table~\ref{tab:zero-shot-ranking}).\par}

\begin{table*}[t]
  \centering
  \caption{Ranking quality of zero-shot scores and the headroom left by each default threshold (80 predicates, \%). ``Accepted'' is the share of pairs predicted positive; the reference accepts 19.79\%. ``Best'' uses the best single threshold per predicate, an upper bound chosen with the evaluation labels.}
  \label{tab:zero-shot-ranking}
  \begin{tabular}{lrrrrrrr}
    \toprule
    Method & AUROC & AP & Accepted & F1 (default) & F1 (best) & Accuracy (default) & Accuracy (best) \\
    \midrule
    WGD        & 91.67 & 75.05 & 16.10 & 62.60 & 69.92 & 87.13 & 90.67 \\
    Ettin-encoder-1b & 95.41 & 84.26 & 14.35 & 60.81 & 77.29 & 87.93 & 92.91 \\
    d1-2B      & 95.30 & 85.19 & 14.71 & 69.02 & 78.31 & 90.44 & 92.75 \\
    Head-Linear & 86.65 & 63.26 & 19.22 & 51.16 & 59.96 & 82.00 & 88.51 \\
Head-MLP    & 87.62 & 62.69 & 19.56 & 52.21 & 60.04 & 82.47 & 88.63 \\
    \bottomrule
  \end{tabular}
\end{table*}

\paragraph{Default thresholds.}
The models differ most in how many documents they accept. Ettin-encoder-1b accepts 4.05\% of GovReport documents where the reference accepts 10.57\%, which yields 97.91\% precision at 39.95\% recall. WGD accepts 10.78\%, with precision and recall both near 70\%. This gives WGD a 13.36-point F1 lead $[5.68, 20.22]$ and the higher F1 on 17 of the 20 GovReport predicates. The lead is a threshold effect: Ettin-encoder-1b ranks GovReport documents better (AUROC 97.54\% against 95.13\%). Over all predicates, WGD's zero threshold gives an F1 7.32 points below that of its best threshold, compared with 9.30 for d1-2B and 16.48 for Ettin-encoder-1b.

On the three selective corpora, WGD's default is close to its F1 optimum. The F1-optimal threshold on its logit averages $-0.03$ on BigPatent, 0.01 on GovReport, and 0.15 on DBPaper. d1-2B behaves differently: its zero threshold sits at the accuracy optimum on GovReport and DBPaper ($-0.06$ and $-0.05$), and it accepts fewer documents than WGD on all three corpora (9.51\% against 14.27\% on DBPaper). A likely cause is the training prior. The classification and mined training groups contain 22\% to 38\% positives (Section~\ref{sec:training-data}), above the 11\% to 16\% prevalence here, which pulls the student's scores for uncertain documents upward.

On PubMed, in contrast, all three models accept fewer documents than the reference (23\% to 30\% against 41.15\%), with precision above 91\% and recall between 54\% and 65\%. PubMed's predicates are broad, and the reference applies them more liberally than any of the three models. With 100 labels, calibration raises WGD's acceptance rate on PubMed from 23.00\% to 37.39\% (Section~\ref{sec:calibration-sample-size}).

\paragraph{Ranking.}
With thresholds set aside, WGD trails both d1-2B and Ettin-encoder-1b. Its AUROC is 91.67\% against 95.30\% for d1-2B and 95.41\% for Ettin-encoder-1b, and its AP is about ten points lower. The cross-encoder and the decision model are indistinguishable as rankers (AUROC difference $-0.11$ $[-0.93, 0.58]$), so the 8.20-point zero-shot F1 lead of d1-2B over Ettin-encoder-1b also comes from its threshold. WGD ranks documents worse (3.74 AUROC points lower), but its default threshold is better placed, so the zero-shot F1 scores are close.

\paragraph{Where the ranking gap lies.}
The gap to the teacher (d1-2B) is uneven across predicates. Its median is 1.27 AUROC points on GovReport, about 3.0 on BigPatent and PubMed, and 5.86 on DBPaper. Every GovReport predicate names a subject area (``describes a report about tax policy, IRS administration, \ldots''), and there WGD reaches 95.13\%. On DBPaper, five predicates account for most of the deficit, with gaps of 12.6 to 17.1 points. Each asks what kind of contribution a paper makes or how it argues, not what it is about (e.g., introducing a new system). WGD's AUROC is 78.39\% on these five and 92.47\% on the other 15; the teacher's is 92.64\% and 96.94\%. WGD performs well on topic-identification tasks, but lags behind d1-2B and Ettin-encoder-1b on tasks requiring deeper reasoning. One possible factor is WGD's nine-token receptive field, which limits each feature to local evidence. A topical predicate names words that, together with their embedding neighbors, occur in matching documents and fit in a nine-token window. A contribution-type predicate must be inferred from cues that the predicate does not mention and that depend on the document as a whole. The receptive field may not be the only cause, however: fine-tuning with 1,000 labels raises the average AUROC of the same architecture to 94.69\% (Section~\ref{sec:weight-initialization}). 

\paragraph{Consistency with the teacher.}
WGD reproduces its teacher's decision on 89.51\% of pairs, more often than it agrees with the reference (87.13\%). As a result, 44\% of WGD's disagreements with the reference are disagreements the teacher has too (58\% on PubMed). Where student and teacher differ, the reference sides with the student in 35\% of cases. Nearly half of the residual error is therefore inherited from the teacher; a teacher better aligned with the reference would reduce it.

\paragraph{Distance-based zero-shot.}
The embedding baseline shows that a large encoder does not provide a decision rule by itself. It accepts 87.64\% of pairs, so its accuracy (28.76\%) is far below the all-negative floor, and its precision (21.45\%) is 1.65 points above the base rate. The negated statement lies farther from almost every document than the affirmative one, whatever the document says. The contrast is weak even as a ranking signal: the margin between the two distances has an AUROC of 73.30\%, below the 85.24\% obtained from similarity to the affirmative statement alone. The embedding captures topical relatedness but not whether the predicate holds. Both values are below WGD's 91.67\%, although the encoder has 7.6B parameters. It must compress each document into one vector before the predicate is known, whereas WGD decides what to extract after reading the predicate. 

\subsection{Effect of Calibration Sample Size}
\label{sec:calibration-sample-size}

\begin{figure}[!t]
\centering
\includegraphics[width=\linewidth,page=2]{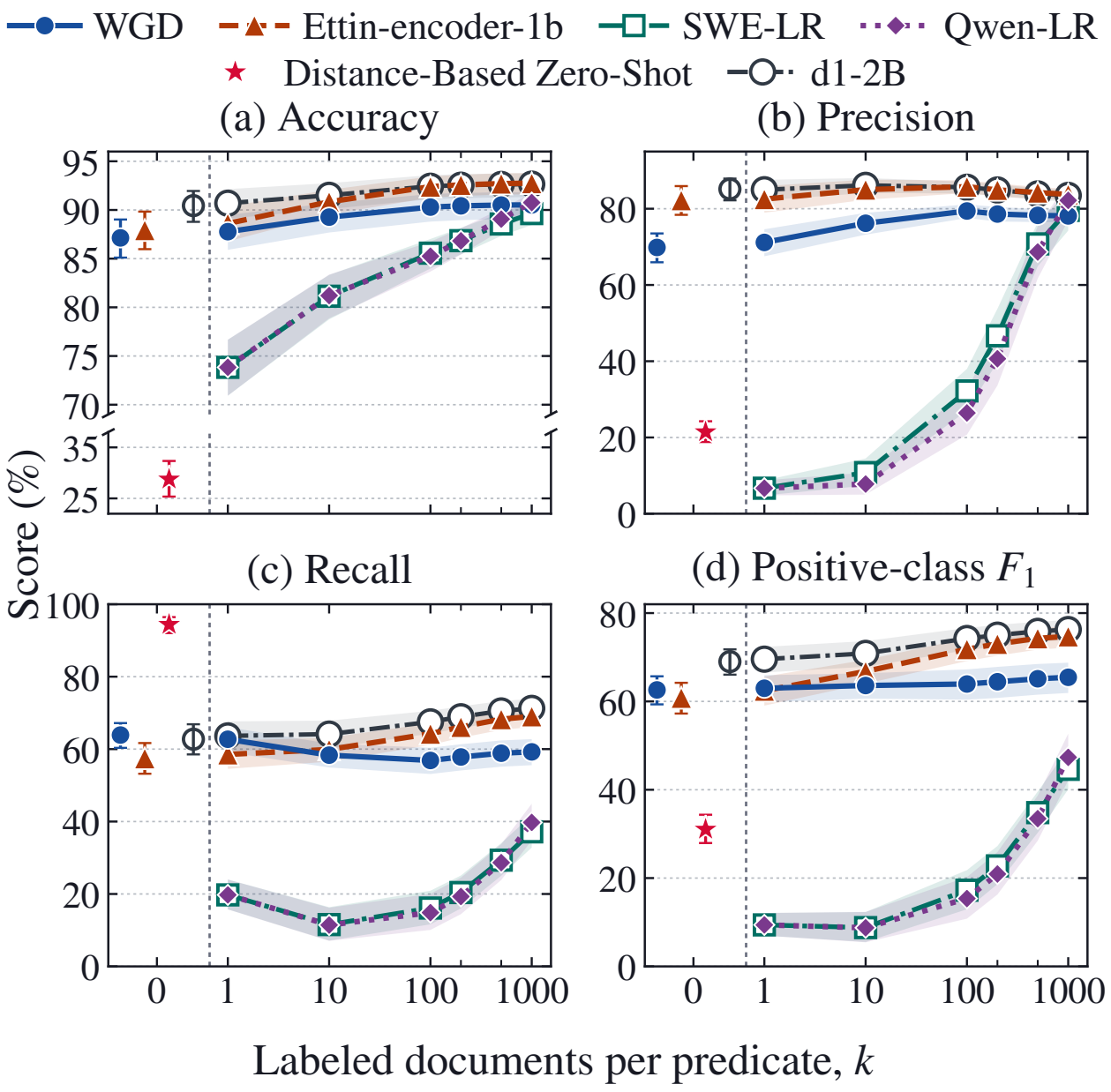}
\caption{Filtering quality on held-out documents as the number of labels per predicate increases. The separate points at $k=0$ show zero-shot performance. Positive budgets use a logarithmic scale. Shading and error bars show 95\% bootstrap confidence intervals over predicates. The distance-based baseline is evaluated only at $k=0$. The accuracy axis has a break.}
\Description{Four panels compare accuracy, precision, recall, and positive-class F1 against labeled documents per predicate for WGD, Ettin-encoder-1b, SWE-LR, Qwen-LR, and d1-2B, with a separate distance-based zero-shot point. Shading and error bars show 95 percent bootstrap intervals; the accuracy axis has a break.}\label{fig:calibration}
\end{figure}
\begin{figure}[!htbp]
\centering
\includegraphics[width=\linewidth,page=3]{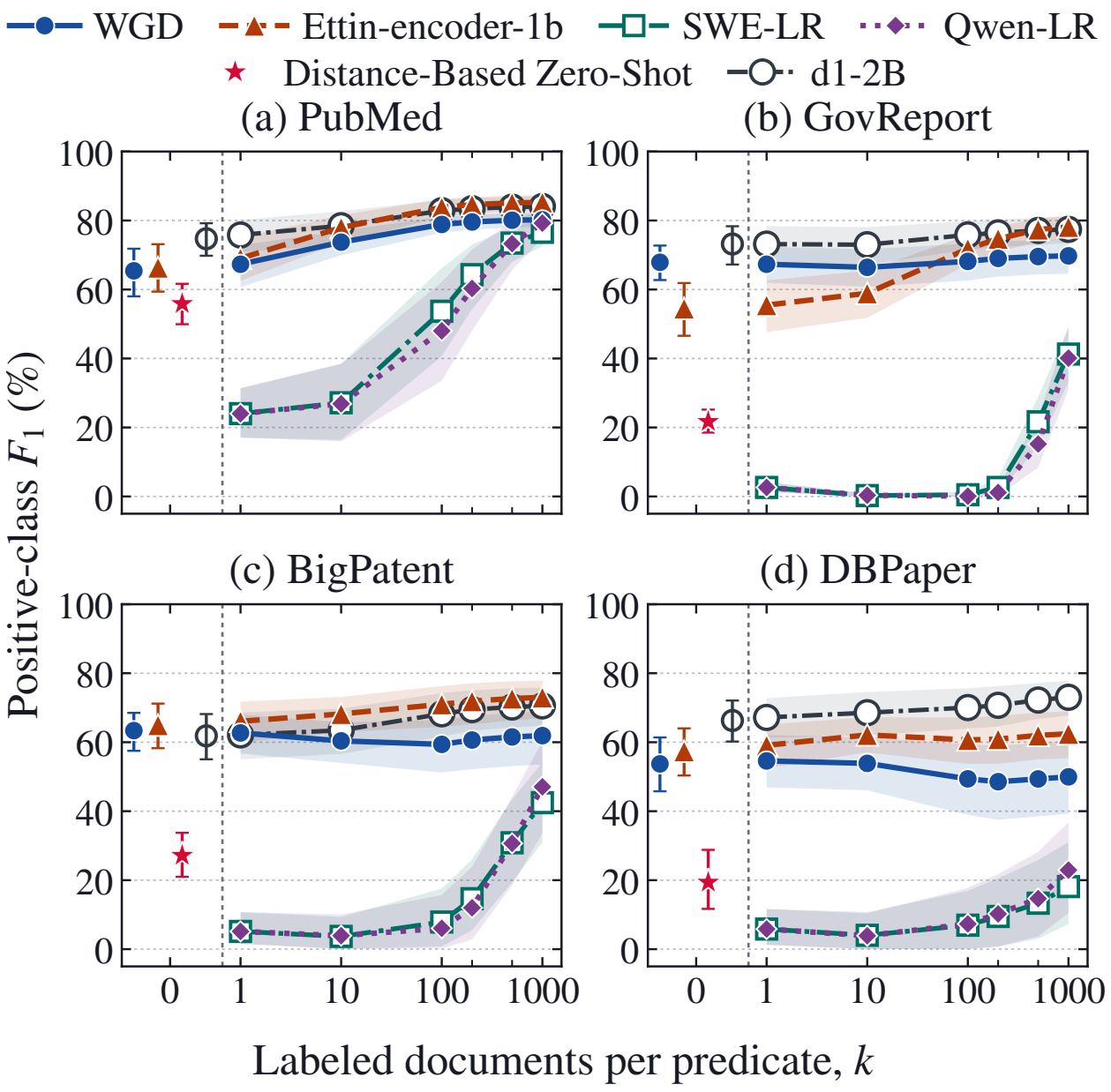}
\caption{Held-out $F_1$ averaged over 20 predicates per corpus. For $k>0$ we use five matched draws at 1, 10, 100, 200, 500, and 1,000 labels (log scale). Shading and zero-shot error bars show 95\% bootstrap intervals. The distance-based baseline is evaluated only at $k=0$.}
\Description{Four panels show positive-class F1 against labeled documents per predicate for PubMed, GovReport, BigPatent, and DBPaper, comparing WGD, Ettin-encoder-1b, SWE-LR, Qwen-LR, and d1-2B with a distance-based zero-shot point. Shading and error bars show 95 percent bootstrap intervals.}\label{fig:calibration-f1-by-corpus}
\end{figure}

With 100 labels per predicate, all three frozen models come within about half a point of their optimal-threshold accuracy (Figure~\ref{fig:calibration}). WGD's accuracy rises from 87.13\% to 89.26\% with ten labels and to 90.29\% with 100, just 0.38 points $[0.31, 0.47]$ below its 90.67\% bound. Ettin-encoder-1b and d1-2B show similar trends, reaching within 0.52 and 0.32 points of their respective bounds at $k = 100$. Since calibration leaves the ranking unchanged, the remaining accuracy gap largely reflects ranking quality. For $k \geq 100$, Ettin-encoder-1b and d1-2B lead WGD by 2.1 to 2.2 points, closely matching the gaps between their accuracy bounds (2.24 and 2.08 points).

\paragraph{Comparison with per-predicate training methods.}
The LR baselines show how many labels a per-predicate classifier needs to approach zero-shot WGD. With ten labels both reach 81.1\% to 81.2\%, one point above the all-negative floor. With 200 labels per predicate, they come within about 0.3 points of zero-shot WGD in accuracy (86.85\% and 86.82\% against 87.13\%), but they do not match its F1 within 1,000 labels: 44.62\% and 47.34\% against 62.60\%. On highly selective corpora, LR trained on few labeled examples returns almost nothing; for example, at $k = 100$ on GovReport, both LR baselines accept at most 0.05\% of total documents, so their 89.4\% accuracy is the all-negative floor. SWE-LR reads the static embeddings that WGD starts from, so the 18-point F1 difference between WGD with no labels and SWE-LR with 1,000 is what generated convolutional filters add over mean pooling. Replacing those embeddings with a nearly 200 times larger Qwen3-Embedding encoder adds 1.13 accuracy points and 2.71 F1 points at $k = 1{,}000$. One possible reason is that general-purpose embeddings lose some of the information needed for fine-grained classification~\cite{kim_fast_2026, zhang_scaledoc_2026}.

\paragraph{Why calibration improves accuracy more than F1.}
With 100 labels per predicate, WGD's accuracy rises from
87.13\% to 90.29\%, but its F1 rises only from 62.60\%
to 63.94\%. Specifically, calibration improves F1 by 13.44 points on PubMed, leaves it nearly unchanged on GovReport ($+0.26$), and reduces it on BigPatent ($-3.99$) and DBPaper ($-4.34$)
(Figure~\ref{fig:calibration-f1-by-corpus}). These differences arise because the thresholds that maximize
accuracy and F1 generally differ. Cross-entropy calibration
estimates the probability that a document matches the
predicate. Under perfect calibration, accepting documents
with a probability above 0.5 maximizes accuracy. Maximizing
F1 typically requires a lower threshold, since accepting
additional matches can improve recall enough to compensate
for the loss in precision. For WGD, the accuracy-optimal
threshold exceeds the F1-optimal threshold on 79 of 80
predicates. With 100 labels, the fitted threshold exceeds
the F1-optimal threshold on 78 of them.

Whether this shift improves F1 depends on where WGD starts.
On PubMed, the zero-shot threshold is too high. WGD accepts
23.00\% of documents, compared with 41.15\% for the
reference. Calibration lowers the threshold by 0.74 logits
on average, increasing the acceptance rate to 37.39\% and
recovering many previously missed matches. On the other
three corpora, WGD's zero-shot threshold is already close
to the F1 optimum
(Section~\ref{sec:zero-shot-filtering}). Calibration raises
the threshold by 0.44 to 0.84 logits, making the filter
more selective. Recall falls by 10 to 23 points, largely
offsetting or outweighing the gains in precision. Across
all four corpora, WGD gains 9.56 points in precision and
loses 7.01 points in recall.

The same distinction explains why Ettin-encoder-1b overtakes
WGD in F1 after calibration. Ettin-encoder-1b starts with a
threshold well above both the accuracy and F1 optima on
GovReport, by 2.2 to 2.5 logits. Lowering the threshold
therefore improves both metrics. At $k = 100$, WGD's
13.36-point zero-shot F1 lead on GovReport becomes a
3.67-point deficit. Across all four corpora,
Ettin-encoder-1b's F1 rises from 60.81\% to 71.83\%,
a gain of 11.02 points compared with WGD's 1.34.
The regularization penalty on $b$ initially limits how far
the fitted threshold can move from zero. On GovReport,
the threshold falls from $-1.32$ at $k = 100$ to $-2.02$
at $k = 1{,}000$, helping explain why Ettin-encoder-1b's
F1 continues to improve even after its accuracy has
largely saturated.

\paragraph{Preserving recall through prevalence matching.}
To improve F1 with the same $k$ labels while giving up
less recall, we test an alternative thresholding rule
motivated by the observation that cross-entropy calibration
causes WGD to accept fewer documents than the reference
on the three selective corpora. For each predicate, we
estimate the fraction of matching documents (its prevalence)
from the $k$ labeled examples. We then rank all documents
by their WGD scores and accept the top fraction given by
the estimated prevalence. This rule leaves the document
ranking unchanged and uses the labels only to determine
how many documents to accept.

At $k = 100$, prevalence matching raises WGD's F1 from
63.94\% under cross-entropy calibration to 66.87\%, a gain
of 2.93 points $[1.72, 4.24]$. It recovers 10.28 points
of recall at a cost of 0.57 points in accuracy.
Moreover, F1 matches or exceeds zero-shot performance on
all four corpora. The rule is sensitive to the number of
labels, however. With ten labels, prevalence estimates
are unreliable, especially for selective predicates, and
F1 falls to 44.65\%, well below the zero-shot F1 of 62.60\%.

The choice of thresholding rule therefore depends on how the filter is used. When WGD serves as a prefilter for
an LLM, preserving recall is particularly important:
the LLM can reject false positives, but it cannot recover
matches that WGD has already discarded. When WGD makes
the final filtering decision, the higher precision of
cross-entropy calibration may be preferable.

\subsection{Scan Throughput and Preparation Cost}
\label{sec:scan-throughput}
\begin{table}[t]
\centering
\caption{Warm scans with one predicate per batch. M and G denote millions and billions. Asterisks mark equivalent rates on cached vectors. Preparation times are means per predicate in milliseconds. Dashes indicate no predicate-specific preparation. LR times correspond to $k{=}100$ and $1{,}000$. WGD's generation time excludes building its lookup table (105.54 ms on the CPU, 2.61 ms on the A6000).}
\label{tab:throughput}
\small
\setlength{\tabcolsep}{0pt}
\begin{tabular*}{\columnwidth}{@{\extracolsep{\fill}}lrr@{\hspace{10pt}}rr@{}}
\toprule
 & \multicolumn{2}{c}{Ryzen 7 9700X} & \multicolumn{2}{c}{RTX A6000} \\
\cmidrule(r){2-3}\cmidrule(l){4-5}
Method & Tokens/s & Prep. (ms) & Tokens/s & Prep. (ms) \\
\midrule
d1-2B            & 622     & ---        & 14,865  & --- \\
Ettin-encoder-1b & 562     & ---        & 20,615  & --- \\
SWE-LR$^{*}$     & 22.96G  & 2.67/5.12  & 112.28G & 9.47/17.39 \\
Qwen-LR$^{*}$    & 654.16M & 3.84/15.48 & 9.80G   & 10.13/18.69 \\
\textbf{WGD}     & 28.90M  & 291.73     & 117.84M & 15.40 \\
\bottomrule
\end{tabular*}
\end{table}

\paragraph{Protocol.}
We measure throughput on an AMD Ryzen 7 9700X
and an NVIDIA RTX A6000. Each batch contains one predicate
and $B$ distinct documents, sampled across document length
octiles within each corpus. The decision model (d1-2B) and
the cross-encoder (Ettin-encoder-1b) both run in BF16.
We tune the batch size separately
for each model on each device to select the batch size with peak
throughput, then evaluate all 80 predicates at that batch
size (Table~\ref{tab:throughput}). Each configuration is warmed up with inputs and weights
resident in memory, with GPU synchronization before and
after each timed interval. Reported times are based on
a single pass for d1-2B and Ettin-encoder-1b and the median
of seven runs for WGD and the embedding-based classifiers.
Throughput counts document tokens per second, excluding
loading, data transfer, document embedding,
and predicate preparation. Predicate preparation time is
reported separately as an average over all 80 predicates.

\paragraph{Scan rate.}
WGD scans 28.90M document tokens/s on the CPU and 117.84M on the A6000 (Table~\ref{tab:throughput}). This translates
to a speedup of roughly $50{,}000\times$ over d1-2B and Ettin-encoder-1b on the CPU and $6{,}000$--$8{,}000\times$ on the GPU. Even on the CPU, WGD outperforms both models running on the A6000 by more than three orders of magnitude. In a separate full-collection experiment on the A6000, WGD scores all 941,780 document--predicate pairs (20 predicates per corpus, each applied to every document in that corpus) in 2.58~s, excluding weight generation.

\paragraph{Preparation and break-even.}
For each new predicate, WGD generates model weights and builds a lookup table that caches the first convolution's response to each token for reuse across documents.
Together, these steps take 397~ms on the CPU and 18~ms
on the A6000. Despite this upfront cost, WGD's much higher
scan rate allows it to break even quickly. Using the cost
model in Section~\ref{sec:problem-definition} and the
throughput measurements in Table~\ref{tab:throughput},
we estimate that WGD recovers its preparation cost within
two average-length documents relative to either d1-2B or
Ettin-encoder-1b on both devices. For a single predicate over all 47,089 documents, the projected total runtime of WGD, including preparation, is 0.766~s on the CPU and 0.108~s on the A6000. By comparison, d1-2B and Ettin-encoder-1b require an estimated 717~s and 517~s on the A6000, respectively.

\paragraph{End-to-end latency.}
The embedding-based classifiers achieve 23 to 953 times
the scan throughput of WGD because each document is
represented by a single precomputed vector. Their
end-to-end cost, however, also includes document embedding
and label collection.

Document embedding is a one-time cost that can be amortized
across predicates. Embedding the entire collection with
Qwen3-Embedding-8B takes 3,085~s and requires 18.4~GiB
of peak GPU memory. Label collection, in contrast, incurs
a cost for every new predicate. With 32 concurrent requests
to the reference model, collecting 100 labels takes 149~s
and 1,000 labels takes 548~s. Since the embedding-based
classifiers need 200 labels to approach WGD's zero-shot
accuracy (Section~\ref{sec:calibration-sample-size}), even
with precomputed embeddings, processing a new predicate
takes minutes, compared with an estimated 0.77~s for
zero-shot WGD on the CPU.

Label collection also accounts for most of the latency
of WGD calibration. The first 100 labels improve accuracy
by 3.16 points at a cost of about 2.5 minutes, while the
next 900 yield 0.23 additional points for another
6.6 minutes. At this collection size, zero-shot WGD is the best-performing method evaluated that supports interactive filtering without waiting for labels or expensive
per-document Transformer inference.
\subsection{Ablation Studies}
\label{sec:weight-initialization}
\begin{figure}[t]
\centering
\includegraphics[width=\linewidth]{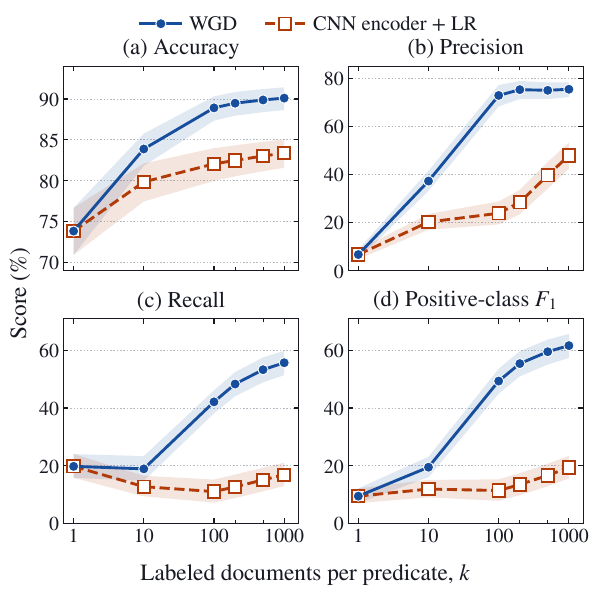}
\caption{Comparison of WGD and CNN encoder + LR across labeling budgets. Both feature extractors are frozen, and a separate linear classification head is trained for each predicate using $k$ labeled documents. The panels report accuracy, precision, recall, and positive-class $F_1$.}
\Description{Four line plots show accuracy, precision, recall, and positive-class F1 versus labeled documents per predicate. WGD generally outperforms CNN encoder plus logistic regression as the labeling budget increases.}
\label{fig:wgd-cnn-comparison}
\end{figure}

\begin{table}[t]
  \centering
  \small
  \setlength{\tabcolsep}{3pt}
  \caption{Held-out accuracy and positive-class F1 (\%) by CNN initialization and adaptation method. Both training conditions use the same 30 updates and labeled documents. Without adaptation, the generated CNN reaches 87.13\% accuracy and 62.60\% F1.}
  \label{tab:initialization}
  \resizebox{\ifdim\width>\columnwidth\columnwidth\else\width\fi}{!}{%
  \begin{tabular}{@{}llrrr@{\hspace{8pt}}rrr@{}}
    \toprule
    & & \multicolumn{3}{c}{Accuracy} & \multicolumn{3}{c}{F1} \\
    \cmidrule(lr){3-5} \cmidrule(l){6-8}
    Initialization & Adaptation & $k{=}10$ & $k{=}100$ & $k{=}1{,}000$ & $k{=}10$ & $k{=}100$ & $k{=}1{,}000$ \\
    \midrule
    Random    & Train CNN & 80.94 & 85.11 & 90.10 & 9.09 & 15.82 & 42.59 \\
    Generated & Train CNN & 86.02 & 90.07 & \textbf{92.47} & 26.40 & 49.18 & \textbf{68.95} \\
    Generated & Calibrate & \textbf{89.26} & \textbf{90.29} & 90.52 & \textbf{63.60} & \textbf{63.94} & 65.46 \\
    \bottomrule
  \end{tabular}%
  }
\end{table}

We investigate how much WGD benefits from generating predicate-specific weights, how these weights can be adapted with labeled examples, and whether a simpler architecture can achieve comparable filtering quality.

\paragraph{Generated vs. random initialization.} To evaluate the quality of the generated weights as an initialization, we train the same CNN starting from either random or generated weights. In both cases, we freeze the word embeddings and layer normalization and update the two convolutional layers and the classification head for 30 full-batch Adam steps with a learning rate of $10^{-3}$.

Generated initialization consistently outperforms random initialization across all labeling budgets (Table~\ref{tab:initialization}). The advantage is most pronounced when labels are scarce. With 100 labels, the randomly initialized CNN achieves 85.11\% accuracy but only 15.82\% F1, as it fails to identify most matching documents. Starting from generated weights raises F1 to 49.18\%. Even with 1,000 labels, generated initialization retains a 26.36-point advantage in F1. We attribute this advantage to the predicate description, which provides information about which patterns to detect that is difficult to learn from a small labeled sample alone.

\paragraph{Calibration vs. fine-tuning.} We compare two ways to use a limited labeling budget on a generated CNN: calibrating its scores and fine-tuning its weights. Table~\ref{tab:initialization} shows that calibration is more effective when labels are scarce. With ten labels, fine-tuning reduces F1 from 62.60\% to 26.40\%. On selective corpora, such a small sample typically contains one or two positive examples, making the classifier prone to rejecting most documents. On GovReport, for example, fine-tuning reduces the fraction of accepted documents from 10.78\% to 1.76\%.

As more labels become available, fine-tuning begins to improve the document ranking itself. AUROC rises from 91.67\% before fine-tuning to 94.69\% with 1,000 labels. Fine-tuning overtakes calibration in accuracy at $k = 200$ and in F1 at $k = 1{,}000$. The improvement in F1 emerges earlier on PubMed, where positive examples are more frequent. With 1,000 labels, fine-tuned WGD reaches 92.47\% accuracy, exceeding the optimal-threshold accuracy of the frozen model by 1.80 points $[1.40, 2.24]$. This is comparable to calibrated Ettin-encoder-1b and d1-2B, while WGD retains the scan efficiency of the CNN. However, its F1 remains 5.8 and 7.3 points below the two models, respectively.

\paragraph{Contributions of individual layers.} To identify which layers account for the improvement from fine-tuning, we replace one layer at a time in the original generated CNN with its fine-tuned counterpart, keeping all other weights unchanged. At $k = 1{,}000$, replacing the first convolutional layer alone recovers the full accuracy of the fine-tuned model (92.47\%). Replacing only the second convolutional layer or the classification head yields much smaller improvements. Similarly, training only the classification head achieves 90.49\% accuracy, nearly identical to calibration alone (90.52\%). Most of the improvement therefore comes from refining the token patterns detected by the first convolutional layer.

After fine-tuning, the CNN's AUROC approaches that of the teacher (94.69\% vs.\ 95.30\%). The architecture thus has the capacity to rank documents better than it does zero-shot, leaving room to improve the weight generator.

\paragraph{Predicate-specific features.} Given the importance of the first convolutional layer, we examine whether a single CNN can extract useful features for all predicates. A shared feature extractor would allow document representations to be computed once and reused across predicates.

To test this alternative, we train a predicate-independent CNN using the same architecture, training data, and distillation objective as WGD. We freeze both the shared and generated feature extractors and train a separate linear classifier for each predicate using the same $k$ labeled documents.

Figure~\ref{fig:wgd-cnn-comparison} shows that predicate-specific features outperform shared ones. With 1,000 labels, the linear classifier achieves 61.70\% F1 on generated features, compared with 19.35\% on shared features. Conditioning feature extraction on the predicate reduces the supervision needed to identify matching documents: generated features with just ten labels already match the F1 of shared features with 1,000 labels.

\paragraph{Generating only the classification head.} Another way to reuse document representations is to generate a predicate-specific classification head over precomputed embeddings, as in Hypencoder. This design avoids running convolutional layers during a scan. We evaluate two variants, Head-Linear and Head-MLP, which generate a linear classifier and a multilayer perceptron, respectively, over mean-pooled static word embeddings. Both variants use the same generator, training data, and training schedule as WGD.

With sufficient supervision, these embeddings support high-quality classification. Training a linear classifier or an MLP on 80\% of the reference labels yields AUROC scores of 93.50\% and 94.28\%, respectively. Generating these classifiers directly from predicate descriptions, however, proves more difficult. Head-Linear and Head-MLP achieve zero-shot AUROC scores of 86.65\% and 87.62\%, compared with 91.67\% for WGD. The gap persists across all four corpora and remains after calibration. Head-MLP generates nearly as many parameters as WGD, so the number of generated parameters alone does not explain the difference.

Generating only the classification head increases scan throughput. Head-MLP processes precomputed document embeddings 16.4 times faster than WGD on the CPU and 60 times faster on the A6000. This improvement comes at the cost of lower filtering quality and requires document embeddings to be computed in advance.

Our comparison is limited to fixed static word embeddings. WGD learns its embedding table jointly with the generator, whereas both head-only variants use the original embedding table. Whether jointly trained embeddings or contextual document embeddings can narrow the quality gap remains an open question.
\section{Related Work}

\paragraph{Semantic operators and proxy cascades}
Declarative systems such as LOTUS~\cite{patel_semantic_2025}, Palimpzest~\cite{palim}, DocETL~\cite{shankar_docetl_2025}, ThalamusDB~\cite{jo_thalamusdb_2024}, and UQE~\cite{dai_uqe_2024} expose LLM-evaluated predicates as query operators, and production engines now offer them in SQL~\cite{liskowski_cortex_2026,chung_100x_2026}.
One LLM call per row dominates their cost, so some of these systems adopt the proxy cascade developed for video analytics~\cite{kang_noscope_2017,lu_accelerating_2018,kang_approximate_2020}: a cheap proxy scores every row, and only rows it cannot decide reach the oracle.
Current proxies fall into three families~\cite{kim_fast_2026}.
\emph{Prebuilt} proxies run a smaller LLM on every document~\cite{patel_semantic_2025,zeighami_cut_2025,liskowski_cortex_2026}; Task Cascades~\cite{shankar_task_2026} and CascadeFilter~\cite{he_cascadefilter_2026} also vary the operation or the part of the document that the cheaper model reads.
\emph{Online-trained} proxies label a sample with the oracle and fit a query-specific model over precomputed document embeddings: a lightweight classifier~\cite{alaparthi_scalellm_2025,chung_100x_2026}, a contrastively trained scorer in ScaleDoc~\cite{zhang_scaledoc_2026}, a graph attention network in OASIS~\cite{zou_towards_2026}, or a hybrid of representation models~\cite{kim_fast_2026}; Falcon~\cite{liu_falcon_2026} replaces the trained classifier with a lightweight multi-view proxy built from LLM-derived priors and a small labeled sample.
\emph{Model-free} methods such as CSV~\cite{hou_beyond_2026} cluster the embeddings and propagate sampled oracle labels within each cluster.
Orthogonally, SUPG~\cite{kang_approximate_2020}, BARGAIN~\cite{zeighami_cut_2025}, and ACTIS~\cite{marchant_actis_2026} select cascade thresholds so that the result meets a user-specified quality target with high probability.
A recent empirical study finds that the oracle calls a cascade can avoid are bounded by the quality of its proxy, and that the cost of constructing the proxy can outweigh the savings~\cite{hou_cascadeability_2026}.

WGD replaces the trained proxy with a classifier that is generated from the predicate text and needs no precomputed document vectors.
Online-trained proxies are limited by their sample efficiency (Section~\ref{sec:calibration-sample-size}).
The generated classifier is complementary to threshold selection, since its scores can feed any of the procedures above.

\paragraph{Zero-shot classification}
Yin et al.~\cite{yin_benchmarking_2019} cast zero-shot classification as entailment: a candidate label becomes a hypothesis that a cross-encoder reads together with each document; our Ettin-encoder-1b baseline is a model of this kind.
Training such models on many classification datasets yields universal classifiers~\cite{laurer_building_2023}.
In a corpus scan, the same hypothesis is paired with every document, yet a cross-encoder repeats the full Transformer computation for each pair.
Embedding-based classification avoids this by encoding each document once.
As Radford et al.~\cite{radford_learning_2021} observe, the text encoder then acts as a hypernetwork that produces only a linear classifier over a fixed representation.
Without labels, the classifier direction must come from the embedding of the predicate text.
Our distance-based baseline shows that this direction separates documents poorly (Section~\ref{sec:zero-shot-filtering}).

\paragraph{Distillation into lightweight text models}
Knowledge distillation trains a small student on a teacher's soft predictions~\cite{hinton_distilling_2015}.
It has compressed BERT into a single-layer BiLSTM~\cite{tang_distilling_2019}, transferred cross-encoder rankers to cheaper architectures~\cite{hofstatter_improving_2020}, and produced static word embeddings from sentence encoders~\cite{tulkens_model2vec_2024,wada_static_2025}.
Static embeddings followed by pooling and a linear layer~\cite{joulin_bag_2017}, or by a convolutional layer~\cite{kim_convolutional_2014}, classify text at very low cost, but each such classifier is trained for one fixed task.
Cascade systems distill per query: OASIS fits its proxy to the oracle's judgments on a sample~\cite{zou_towards_2026}, and Kim et al.\ use the oracle's per-document confidence as soft labels~\cite{kim_fast_2026}.
In all of these, the distilled object is a classifier or an encoder, so each new predicate requires new teacher labels and optimization.
WGD distills into the generator instead.
The teacher's probabilities supervise the generator only through the predictions of each generated classifier, so training needs no examples of target weights, and the cost of distillation is paid once and offline.

\paragraph{Text-conditioned weight generation}
A hypernetwork generates the parameters of another network~\cite{ha_hypernetworks_2017}.
Early zero-shot vision models predicted convolutional and fully connected classifier weights from a textual description of an unseen class~\cite{ba_predicting_2015}.
Text2Model~\cite{amosy_text2model_2024} and HyperCLIP~\cite{akinwande_hyperclip_2024} generate or adapt a small image model from class descriptions, and HyperTransformer~\cite{zhmoginov_hypertransformer_2022} generates all weights of a small CNN from a labeled support set.
For text, Shen et al.~\cite{shen_learning_2018} use a meta network to produce convolutional filters conditioned on the input sentence, or on the other sentence of a pair; the meta network is trained for a single supervised task and generates new filters for every input.
HYPTER~\cite{ye_learning_2021}, Text-to-LoRA~\cite{charakorn_text--lora_2025}, and Drag-and-Drop LLMs~\cite{liang_drag-and-drop_2025} map a task description or a few prompts to adapters for a Transformer, which must still process every input.

Closest to our work, Hypencoder~\cite{killingback_hypencoder_2025} generates a small query-specific network that scores one precomputed vector per document for retrieval.
WGD differs in three ways.
First, the generated network performs the entire per-document computation on raw tokens, so a scan needs no document encoder and no index.
Second, the generator emits the feature extractor (two convolutional layers) and not only a scoring head.
Under the same generator, data, and schedule, generating only a linear or MLP head over fixed static-embedding vectors lowers zero-shot AUROC by 4 to 5 points (Section~\ref{sec:weight-initialization}).
Third, a filter must accept or reject each document, so the generated bias and the default threshold matter in a way they do not for retrieval: shifting all scores for a predicate by a constant preserves the ranking but changes which documents pass.

\section{Conlusion}
We presented Weight-Generative Distillation (WGD), a framework for efficient semantic filtering that shifts the cost of knowledge distillation from query execution to offline training. Given a natural language predicate, WGD generates a lightweight CNN in a single forward pass, enabling direct scans over document tokens without query-time labeling, optimization, or precomputed document embeddings. Across 80 predicates spanning four corpora, WGD achieves zero-shot accuracy comparable to that of a Transformer-based cross-encoder (87.13\% vs. 87.93\%) while delivering 5,716× higher scan throughput on the GPU and 51,384× on the CPU. Our ablation studies further demonstrate the importance of generating predicate-specific feature extractors. These results suggest that compiling natural language predicates into lightweight, specialized classifiers is a practical approach to efficient semantic filtering in database systems.

\section{Future Work}
Our results suggest several directions for future work. First, the gap in ranking quality between generated and fine-tuned classifiers indicates that the weight generator has yet to fully exploit the capacity of the underlying CNN. Improving the training data and distillation objective may further narrow this gap. Second, the variation in optimal decision thresholds across corpora motivates developing methods for adapting thresholds to different data distributions without requiring labeled examples. Finally, extending weight-generative distillation to other semantic operators, such as semantic joins and aggregations, could broaden its applicability to more complex database queries.




\bibliographystyle{ACM-Reference-Format}
\bibliography{references,ryan-cites-long}

\end{document}